\PassOptionsToPackage{table}{xcolor}
\documentclass[11pt]{article}
\usepackage[preprint]{acl}

\usepackage{times}
\usepackage{latexsym}
\usepackage[T1]{fontenc}
\usepackage[utf8]{inputenc}
\usepackage{microtype}
\usepackage{inconsolata}
\usepackage{graphicx}
\usepackage{amsmath,amssymb}
\usepackage{booktabs}
\usepackage{enumitem}
\usepackage[normalem]{ulem}
\usepackage{xcolor}
\usepackage{subcaption}
\usepackage{tcolorbox}
\usepackage[ruled,vlined]{algorithm2e}

\SetAlFnt{\small}
\SetAlCapFnt{\small\bfseries}
\SetAlCapNameFnt{\small\bfseries}
\SetAlgoSkip{smallskip}
\SetAlgoInsideSkip{smallskip}
\tcbuselibrary{skins,breakable}
\usepackage{tcolorbox}
\ifcsname promptbox\endcsname
\else
\newtcolorbox{promptbox}[1]{
  title={#1},
  colback=white,
  colbacktitle=black!5,
  colframe=black!45,
  coltitle=black,
  fonttitle=\normalfont\small\bfseries,
  fontupper=\normalfont\small,
  boxrule=0.4pt,
  arc=1mm,
  left=6pt,right=6pt,top=5pt,bottom=5pt,
  before skip=5pt,after skip=5pt,
  before upper={\setlength{\parindent}{0pt}\setlength{\parskip}{3pt}}
}
\fi
\tcbuselibrary{raster}

\usepackage{tcolorbox}
\usepackage{enumitem}

\newtcolorbox{traceprompt}[1]{
  title={#1},
  colback=orange!3!white,
  colframe=teal!65!black,
  colbacktitle=teal!65!black,
  coltitle=white,
  fonttitle=\bfseries,
  fontupper=\small,
  boxrule=0.6pt,
  arc=2mm,
  left=2mm, right=2mm, top=1.5mm, bottom=1.5mm,
  before upper={
    \setlength{\parindent}{0pt}
    \setlength{\parskip}{3pt}
    \setlist[itemize]{nosep,leftmargin=1.4em}
    \setlist[enumerate]{nosep,leftmargin=1.6em}
  }
}

\newtcolorbox{cbodisplaybox}[1]{
  title={#1},
  colback=white,
  colbacktitle=black!5,
  colframe=black!45,
  coltitle=black,
  fonttitle=\normalfont\small\bfseries,
  fontupper=\normalfont\small,
  fontlower=\normalfont\small,
  boxrule=0.4pt,
  after skip=0pt,
  arc=1mm,
  left=6pt,right=6pt,top=5pt,bottom=5pt,
  before upper={\raggedright\setlength{\parindent}{0pt}\setlength{\parskip}{0pt}},
  before lower={\raggedright\setlength{\parindent}{0pt}\setlength{\parskip}{0pt}}
}

\usepackage{tcolorbox}
\usepackage{enumitem}

\providecolor{HyperBlue}{HTML}{426A94}
\providecolor{HyperLight}{HTML}{EDF3F9}
\ifdefined\hypercase\else
\newtcolorbox{hypercase}[1]{
  enhanced standard, breakable,
  toprule at break=0.6pt, bottomrule at break=0.6pt,
  colback=white, colframe=HyperBlue, colbacktitle=HyperLight, coltitle=black,
  fonttitle=\bfseries\small, title={#1}, title after break={#1 (continued)},
  boxrule=0.6pt, arc=1.5mm,
  left=1.8mm, right=1.8mm, top=1.4mm, bottom=1.4mm,
  before skip=0pt, after skip=0pt
}
\fi
\providecommand{\casefield}[1]{\par\smallskip\noindent\textbf{#1}\par\nobreak}
\newcommand{\traceheader}[2][]{%
  \par\noindent
  \begin{minipage}[c]{.70\linewidth}
    \raggedright\casefield{Text}#2
  \end{minipage}\hfill
  \begin{minipage}[c]{.26\linewidth}
    \centering
    \if\relax\detokenize{#1}\relax
      \setlength{\fboxsep}{2pt}%
      \fcolorbox{HyperBlue!40}{HyperLight!45}{%
        \parbox[c][.68\linewidth][c]{\dimexpr\linewidth-2\fboxsep-2\fboxrule\relax}{%
          \centering\scriptsize\color{HyperBlue}Product image}}%
    \else
      \includegraphics[
        width=\linewidth,
        height=.72\linewidth,
        keepaspectratio
      ]{#1}%
    \fi
  \end{minipage}\par
} % traceheader 定义结束
    
\definecolor{ResultBlue}{RGB}{235,243,251}
\definecolor{ResultText}{RGB}{35,85,135}

\newcommand{\myparagraph}[1]{\vspace{0.0mm} \noindent \textbf{#1}.}
\newcommand{\myparagraphunderline}[1]{\par\addvspace{0.25mm}\noindent\uline{#1.}\ }
\definecolor{TraceBlue}{HTML}{426A9A}
\definecolor{TraceLight}{HTML}{EDF3F9}
\newtheorem{definition}{Definition}
\title{TracePAVE: Product Attribute Value Extraction from Batch-Wise Multi-Agent Traces}
\author{
 \textbf{Zian Zhai\textsuperscript{1,2}},
 \textbf{Feng Gao\textsuperscript{2}},
 \textbf{Xiaotao Li\textsuperscript{2}},
 \textbf{Di Hu\textsuperscript{2}},
\\
  \textbf{Fan Gao\textsuperscript{2}},
  \textbf{Dingyuan Wu\textsuperscript{2}},
  \textbf{Xueyuan Li\textsuperscript{2}},
  \textbf{Wenxi Lu\textsuperscript{2}},
\\
  \textbf{Zhaoyu Zhang\textsuperscript{2}},
  \textbf{Ting Nie\textsuperscript{2}}
  \textbf{Xiaoyang Wang\textsuperscript{1}}
\\
  \textsuperscript{1}Univerisity of New South Wales, Sydney, Australia\\
  \textsuperscript{2}Shanghai Dewu Information Group Co., Ltd., Shanghai, China
\\
  \small{
    \textbf{Correspondence:} \href{guanzhi@dewu.com}{guanzhi@dewu.com}
  }
}

\begin{document}
\maketitle
\begin{abstract}
Product attribute extraction in e-commerce is bottlenecked by the difficulty of revealing useful product information from free-form text reliably at scale.
To this end, we present TracePAVE, a batch-wise multi-agent framework for product attribute extraction and continuous schema enrichment.
The extractor identifies claims in product text and maps each claim to an existing or newly proposed attribute. 
The verifier first screens proposed attributes for validity and redundancy, then verifies the extracted values against the source text and flags discrepancies for the extractor to review. 
The judger reviews each candidate’s revision history, accepts the most recent version supported by the evidence, and refers unresolved cases for human review.
Experiments on a real-world large-scale product dataset demonstrate that TracePAVE can reliably automate attribute–value extraction and update the product schema with limited human review.
Online A/B tests further show that the extracted attributes enrich product features and significantly improve downstream semantic retrieval.
\end{abstract}

\section{Introduction}
E-commerce search serves as a critical link between users and products~\citep{amsl2023presenting, satyadharma2025auto}.
Its quality directly affects user experience and platform conversion rates.
To achieve effective search, although Query Parsing (QP) is essential for understanding user intent~\citep{yuan2025semi, xu2024mind}, systems also need a comprehensive understanding of products to align their functionality and specifications with user needs~\citep{kolasani2026progressive}.

On e-commerce platforms, products are associated with Structured Attributes (SA) such as category--property--value (CPV) tables~\citep{dong2020autoknow}, which capture common product attributes.
On the other hand, Unstructured Text (UT), including titles, descriptions, and reviews, provides additional product details and user experiences not covered by these fields~\citep{de2018aspect}.
Extracting these complementary attributes at scale significantly enhances the completeness of product catalogs, enabling more effective search and recommendation~\citep{karamanolakis2020txtract}.

\myparagraph{Challenges in existing methods}
Existing frameworks such as AutoKnow~\citep{dong2020autoknow}, AliCG~\citep{zhang2021alicg}, and COSMO~\citep{yu2024cosmo} demonstrate the effectiveness of large-scale Product Attribute Value Extraction (PAVE) pipelines, but generally operate within governed schemas.
More recent approaches move toward open-ended attribute discovery: MSIT~\citep{li2025open} discovers and validates attributes from multimodal content, while AutoPKG~\citep{hongwimol2026autopkg} uses a multi-agent pipeline to construct a canonical product-attribute knowledge graph from multimodal product content.
Despite the advances, large-scale PAVE in industry still faces two practical dilemmas in extraction quality and review costs.

\myparagraphunderline{Dilemma 1: Coverage and redundancy}
The attribute schema must continually evolve to adequately capture the useful information embedded in complex, noisy product text.
Meanwhile, newly discovered attributes must align with semantics and granularity of the existing schema, avoiding duplicating or conflating distinct characteristics.

\myparagraphunderline{Dilemma 2: Correctness and Manual cost}
Automatically extracted information requires verification before being integrated into the product catalog.
However, automated verification may overlook errors or introduce new ones during revision. 
Human review improves system reliability, but exhaustive review is costly at scale. 

\myparagraph{Our Solution and Contributions}
To address these dilemmas, we propose TracePAVE, a batch-wise multi-agent framework for industrial PAVE.
First, the extractor balances information coverage and schema consistency through two-stage extraction. 
It first discovers evidence-grounded product claims, then induces attributes claim by claim and aligns them with the existing schema. 
The verifier screens attribute definitions alongside their supporting claims before checking value correctness. 
Identified problems are returned to the extractor for targeted refinement. 
The judger then compares candidate versions across the extractor--verifier interaction trajectories against source evidence. 
It admits supported results and refers unresolved cases for human review, balancing correctness and review cost. 
Admitted attributes are reused across subsequent batches to support consistent schema growth.
We summarize the contributions as follows:
\begin{itemize}
\item We develop a two-stage extraction with claim-based attribute screening to preserve useful product information while limiting redundancy during continuous schema evolution.

\item We introduce a trajectory-based admission with selective human review to mitigate errors from multi-agent refinement and reduce manual review costs at industrial scale.

\item We evaluate TracePAVE on a large-scale real-world e-commerce catalog and online A/B tests, demonstrating its effectiveness with substantially reduced human review effort.
\end{itemize}

\section{Related Work}
\myparagraph{Product Attribute Value Extraction}
Earlier PAVE approaches primarily extract values for predefined attributes using supervised models trained on attribute–value annotations, which can be costly to obtain~\citep{putthividhya2011bootstrapped,zheng2018opentag}.
Recent work has moved toward LLM-based extraction with instruction-following and supervised fine-tuning~\citep{hongwimol2025gavel}. 
For example, ExtractGPT extracts attribute--value pairs through attribute descriptions and in-context demonstrations.
However, it still needs pre-defined attributes~\citep{brinkmann2024extractgpt,huang2025attributeforge}.
OA-Mine and Amacer explore open-world attribute discovery, allowing new attributes to emerge from noisy product text~\citep{zhang2022oa,xu2023towards}. 
MSIT further incorporates multimodal evidence and self-correction to improve attribute discovery and validation~\citep{li2025open}.
AutoPKG further integrates attribute discovery and value extraction with dynamic schema construction and canonicalization~\citep{hongwimol2026autopkg}.
Despite this progress, mitigating error propagation, ensuring extraction quality, and controlling review costs remain challenging in industrial deployments.
\section{Preliminaries}
\label{sec:prelim}
\myparagraph{Product Input}
Each product is associated with multiple sources, including SA, such as CPV and retrieval index tables, and UT, such as titles, descriptions, reviews, and related posts.

\begin{figure*}[t]
\centering
\includegraphics[width=1.0\linewidth]{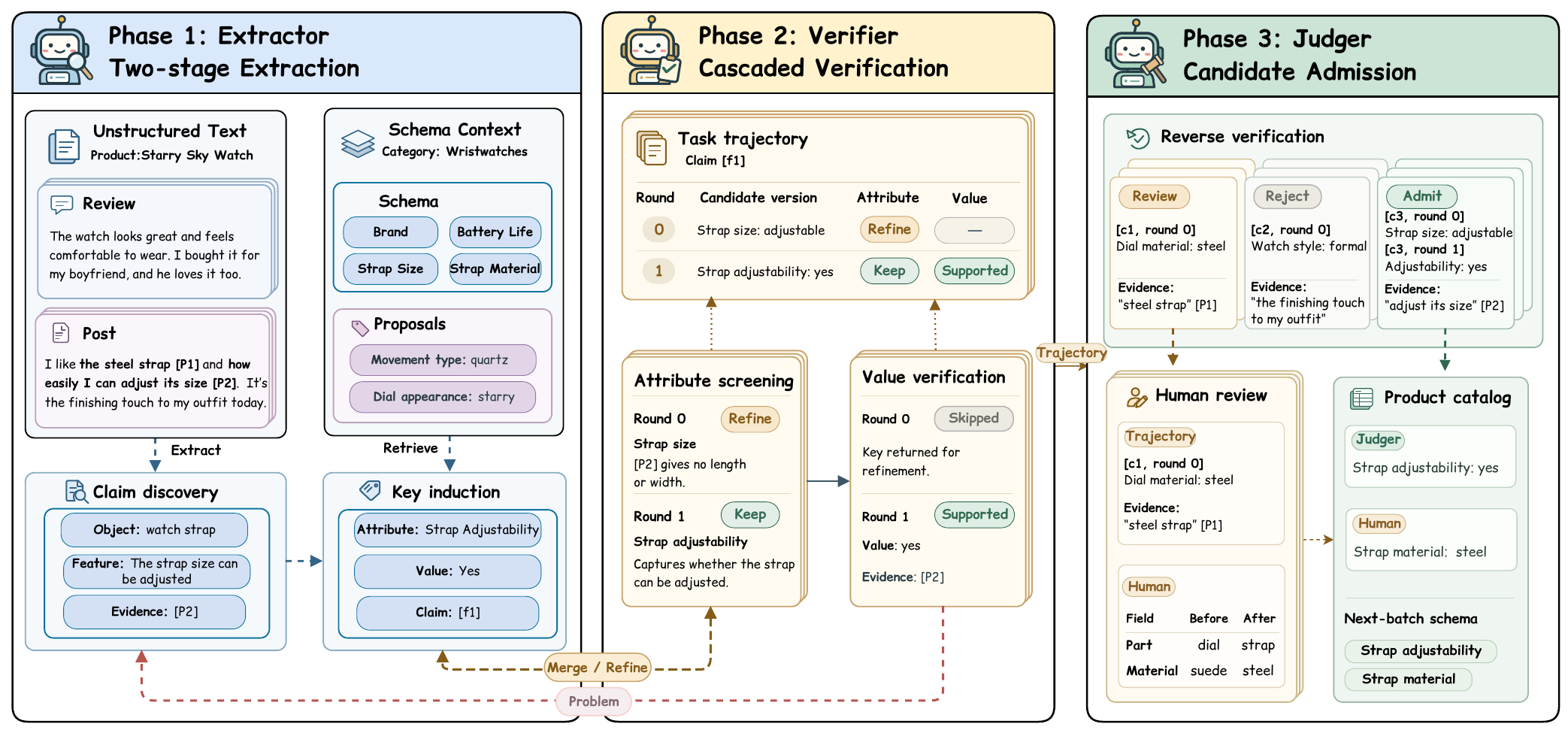}
\caption{The framework of TracePAVE. The extractor maps product claims to attribute--value pairs using schema context. The verifier screens attributes and checks values against the source text. The judger reviews each trajectory in reverse to admit the latest valid pair, reject the candidate, or request human review.
}   
\label{fig:framework}
\end{figure*}

\myparagraph{Product Catalog}
Our product catalog contains two levels: the category level and the product level.
At the category level, each category $c\in C$ has an attribute
schema $S_c=\{(k,d_k,t_k,\mathcal{V}_k)\mid k\in K_c\}$,
where $d_k$ specifies the definition of attribute $k$, $t_k$ defines its value type, and $\mathcal{V}_k$ denotes the set of permitted normalized values.
At the product level, each product $p$ belongs to a category $c$ and is described
by $m_p$ attribute--value pairs $Y_p=\{(k_i,v_i)\}_{i=1}^{m_p}$, where $k_i\in K_c$ and $v_i$ is the corresponding attribute value.

\myparagraph{Task Formulation}
For each category $c\in C$, we initialize $S_c$ by consolidating attribute keys from SA and manually validating their definitions,
value types, and value examples.
Given the UT associated with products in category $c$, our task is to extract attribute-value pairs $Y_p$ for each product $p$ with limited human review, while refining and expanding $S_c$.

\myparagraph{Batch Workflow}
To process large product catalogs, we organize products in each category into batches.
For each category $c$, we partition its products into batches
$\{B_c^{(b)}\}_{b=1}^{M_c}$, where $M_c$ is the number of batches,
and initialize $S_c^{(0)}=S_c$.
For batch $B_c^{(b)}$, we use $S_c^{(b-1)}$ to guide the extraction
of attribute--value pairs $Y_p$ for each product $p\in B_c^{(b)}$
and propose schema updates. Accepted updates yield $S_c^{(b)}$ and are used to process the next batch.
\section{Method}
\label{sec:method}

\subsection{Extractor: Two-Stage Extraction}
To balance extraction coverage and schema consistency, we design a two-stage extractor that identifies product-related information in free-form, noisy UT and then incorporates it into the system schema through alignment and extension. We provide the system prompt template in Appendix~\ref{App:prompt}.

\myparagraph{Claim Discovery}
As guiding extraction with a predefined catalog is prone to biasing the model toward known attributes, limiting its ability to discover useful information in UT~\citep{zhang2022oa,hongwimol2026autopkg}, we therefore instruct the extractor to identify descriptions of the characteristics, functions, or usage behavior of the product using only the category definition.
To reduce the risk of attention dilution, we do not combine all UT sources into a single input.
Instead, we submit the title, description, each review, and each post independently to the extractor.
It organizes each UT into \textit{\textbf{product claims}}, each
recording the object, feature, applicable conditions, and supporting text evidence. 
Notably, we instruct the extractor to exclude statements without concrete product features, such as comments solely about delivery, store service, or personal preferences. 
Formally, given a product $p$ from the category $c$ and an independent UT $UT_p^i \in UT_p$, the claim discovery is denoted as $
F_p=\operatorname{Extract}(UT_p^i, c),$
where $f=(o,h,E)\in F_p,$ is an extracted claim, $o$ identifies the object of the claim, $h$ is the feature description, and $E$ is the supporting text evidence. 

\myparagraph{Key Induction}
Given the product claims extracted in a batch, the extractor next induces their corresponding attributes. 
To reduce the risk of producing overly broad attributes when considering claims collectively, we instruct the extractor to utilize the product category as the reasoning basis to induce an attribute and its definition for each claim individually.
The proposed attribute must be plausible for a product in this category.
Specifically, for a product $p$, the extractor proposes an attribute key and its definition for each claim $f_i$ based on the described feature and category $c_p$: $
(k_i, d_i)=\operatorname{Induce}(f_i, c_p).$
The extractor then aligns the induced attributes with the existing schema. 
For batch $B_c^{(b)}$, let $S_c^{(b-1)}$ denote the schema obtained after processing the previous batch.
For each induced attribute $k_i$, the extractor retrieves the Top-$K$ most semantically relevant attributes from $S_c^{(b-1)}$ and attributes proposed in the current batch.
We denote the retrieved attribute definitions as $R_i$.
The extractor compares the proposed attribute with these definitions to determine whether to reuse an existing attribute or propose a new one: $
(\hat{k}_i, \hat{d}_i)=\operatorname{Decide}(f_i,k_i,d_i,S_c^{(i)}),$
where $\hat{k}_i$ and $\hat{d}_i$ is the resulting attribute key and its definition.
After attribute alignment, the extractor constructs a set of attribute--value candidates for each product: $C_p=\{(\hat{k}_i,v_i,f_i)\}_{i=1}^{N_p}.$
Here, $v_i$ is the extracted value from claim $f_i$. 

\subsection{Verifier: Cascaded Verification}
We design a verifier that uses a cascaded procedure to first screen each proposed attribute and then verify its associated values. We provide the system prompt template in Appendix~\ref{App:prompt}.

\myparagraph{Attribute Screening}
We use a Chain-of-Thought (CoT) prompt~\citep{wei2022chain} to guide the verifier to assess each induced attribute of each attribute--value candidate $c_i \in C_p$ against three criteria:
(1) \textit{\textbf{attribute soundness}}, whether it is reasonable for a product in the category to have the induced attribute based on common sense;
(2) \textit{\textbf{definition fidelity}}, whether the attribute and its definition faithfully reflect the supporting claim and its textual evidence;
(3) \textit{\textbf{schema redundancy}}, whether the proposed attribute can reuse an existing semantically relevant attributes $R_i$ retrieved during key induction. 
The verifier returns \textsc{Refine} with a brief rationale if the induced attribute fails either the soundness or the fidelity check.
Otherwise, it returns \textsc{Merge} if a newly proposed key duplicates an existing key in $R_i$, and \textsc{Keep} if it passes the screening.
We denote the screening process as $
a_i = \operatorname{Screen}\bigl((f_i,\hat{d}_i), R_{i}\bigr),$
where $a_i \in \{\text{Refine}, \text{Merge}, \text{Keep}\}$.

\myparagraph{Candidate Verification}
Once a candidate passes attribute screening, the verifier assesses the extracted value against two criteria: 
(1) \textit{\textbf{evidence correctness}}, whether the source text reflects the extracted value;
(2) \textit{\textbf{object assignment}}, whether the attribute-value pair is assigned to the right object in the source text.
The verifier returns \textsc{Supported} if both criteria are met, or \textsc{Problem} with a brief rationale for its decision.
We denote the verification decision by $y_i = \operatorname{Verify}(c_i, e_i)$, where $e_i$ is the cited evidence and $y_i\in \{\text{Supported}, \text{Problem}\}$.

\subsection{Extractor--Verifier Interaction}
To resolve issues identified during verification, we design an interaction loop that routes verifier feedback to the corresponding extraction stages and resubmits revised candidates for verification.

\myparagraph{Attribute Message}
Both \textsc{Merge} and \textsc{Refine} route the affected candidates back to the extractor for another key induction.
For \textsc{Merge}, the extractor revisits the retrieved attributes $R_i$ to decide whether to merge and, if so, which attribute to merge. 
For \textsc{Refine}, the extractor revisits the supporting claims to revise the attribute.
It then resubmits the affected candidates for another round of attribute screening.

\myparagraph{Value Message}
A \textsc{Problem} decision routes the affected candidate back to the extractor for claim discovery.
Guided by the verifier's rationale, the extractor revisits the source text to extract the correct value and its supporting evidence, or updates the object assignment as needed.
It then repeats key induction on the revised claim and resubmits the resulting candidate for verification.
We record the interaction between the extractor and the verifier as task trajectories.
\begin{definition}[Task trajectory]
For a candidate $c_i$, its task trajectory $\tau_i$ is the ordered sequence of candidate versions and their corresponding verifier feedback:
\begin{equation}
\tau_i =
\left\langle
  \bigl(c_i^{(t)}, a_i^{(t)}, y_i^{(t)}\bigr)
\right\rangle_{t=0}^{T_{\text{max}}}.
\end{equation}
Here, $c_i^{(t)}$ is the candidate version submitted at round $t$, $a_i^{(t)}$ is the attribute screening decision, $y_i^{(t)}$ is the value verification decision, and $T_{\text{max}}$ is the maximum round.
\end{definition}

\subsection{Judger: Candidate Admission}
Iterative revision may not consistently improve the extraction quality.
For example, the extractor may misinterpret feedback and introduce errors, while the verifier may overlook errors or propose unnecessary changes to candidates that are already correct.
We therefore design a judger to compare candidate versions and make an admission decision.

\myparagraph{Reverse verification}
We prompt the judger to examine the candidate versions in $\tau_i$ from the final round to the first, using the criteria from attribute screening and candidate verification. 
The judger returns \textsc{Admit} for the most recent version that satisfies both sets of criteria.
If no version qualifies, the judger examines the text evidence $E$ cited in the claim $f_i$.
If $E$ describes a concrete characteristic, function, or usage behavior of the product, the judger returns \textsc{Refer} and forwards the trajectory for human review. Otherwise, it returns \textsc{Reject}.
We denote this two-step process as $
j_i =
\operatorname{Judge}\!\left(
   \tau_i
\right),$
where $j_i \in \{\text{Admit}, \text{Reject}, \text{Review}\}$.

\myparagraph{Human Review}
We employ human reviewers to examine task trajectories referred by the judger in the current batch. 
Using the source evidence and task trajectories, reviewers extract valid attribute--value pairs and discard cases from which no valid pairs can be extracted.
The manually extracted pairs are then incorporated into the product catalog alongside automatically admitted pairs from the batch, and the updated schema guides extraction in subsequent batches.
We provide the algorithm details of batch-wise TracePAVE in Appendix~\ref{app:batch}

\begin{table*}[t]
  \centering
  \caption{Extraction performance on 0.1\% of the full dataset (20,493 products in total). Bold and underline mark the highest and second-highest scores, respectively.}
  \label{tab:tracepave-results}
  \small
  \setlength{\tabcolsep}{3pt}
  \resizebox{\textwidth}{!}{%
    \begin{tabular}{@{}l|ccc|ccc|ccc|ccc@{}}
      \toprule
      & \multicolumn{6}{c|}{\textbf{Attribute Key}}
      & \multicolumn{6}{c}{\textbf{Attribute Value}} \\
      \cmidrule(lr){2-7}\cmidrule(lr){8-13}
      & \multicolumn{3}{c|}{\textbf{Micro}} & \multicolumn{3}{c|}{\textbf{Macro}}
      & \multicolumn{3}{c|}{\textbf{Micro}} & \multicolumn{3}{c}{\textbf{Macro}} \\
      \cmidrule(lr){2-4}\cmidrule(lr){5-7}
      \cmidrule(lr){8-10}\cmidrule(lr){11-13}
      \textbf{Method} & \textbf{Prec.} & \textbf{Recall} & \textbf{F1} & \textbf{Prec.} & \textbf{Recall} & \textbf{F1}
                      & \textbf{Prec.} & \textbf{Recall} & \textbf{F1} & \textbf{Prec.} & \textbf{Recall} & \textbf{F1} \\
      \midrule
            Direct Extraction
        & 0.849 & 0.836 & 0.842 & 0.842 & 0.860 & 0.850
        & 0.897 & 0.877 & 0.887 & 0.893 & 0.867 & 0.879 \\
      Extraction + Verification
        & 0.881 & 0.818 & 0.848 & 0.873 & 0.852 & 0.862
        & 0.929 & 0.865 & 0.896 & 0.925 & 0.860 & 0.891\\
      AutoPKG (text-only)
        & 0.876 & 0.813 & 0.843 & 0.868 & 0.834 & 0.851
        & 0.932 & 0.851 & 0.890 & 0.928 & 0.853 & 0.888 \\
      \midrule
      \textbf{TracePAVE (Agent Admission)}
        & 0.911 & \underline{0.863} & \underline{0.886} & 0.903 & \underline{0.879} & \underline{0.891}
        & 0.957 & 0.908 & \underline{0.932} & 0.953 & 0.909 & \underline{0.930} \\
      \textbf{TracePAVE (Human Review)}
        & \textbf{0.943} & \textbf{0.876} & \textbf{0.908} & \textbf{0.936} & \textbf{0.892} & \textbf{0.913}
        & \textbf{0.971} & \textbf{0.939} & \textbf{0.955} & \textbf{0.967} & \textbf{0.941} & \textbf{0.954} \\
      \quad w/o Claim Discovery
        & 0.924 & 0.835 & 0.877 & 0.917 & 0.851 & 0.882
        & \underline{0.958} & 0.900 & 0.928 & \underline{0.954} & 0.902 & 0.927 \\
      \quad w/o Reverse Verification
        & \underline{0.935} & 0.830 & 0.880 & \underline{0.928} & 0.846 & 0.884
        & 0.938 & \underline{0.920} & 0.928 & 0.933 & \underline{0.922} & 0.927 \\
      \bottomrule
    \end{tabular}%
  }
\end{table*}

\section{Experiments}
\subsection{Dataset}
We apply our approach to a real-world company e-commerce product system.
The dataset covers over 20 million products across 60 categories, with over 2 million text segments per category.
The predefined product catalog contains 73 attribute types and 1,400 normalized values on average.
See Appendix~\ref{App:data} for more details.

\subsection{Agent Implementation}
We use Qwen3-4B-Instruct-2507 as the base model for all three agents and use zero-shot prompts for each role.
For attribute retrieval in key induction and attribute screening, we use BGE-M3 as the embedding model and Top--$K$ as 5.
We allow the maximum number of revisions $T_{\text{max}}$ to be 2.
For batch--wise processing, we set the batch size to 100.

\begin{figure}[t]
\centering
\includegraphics[width=.5\textwidth]{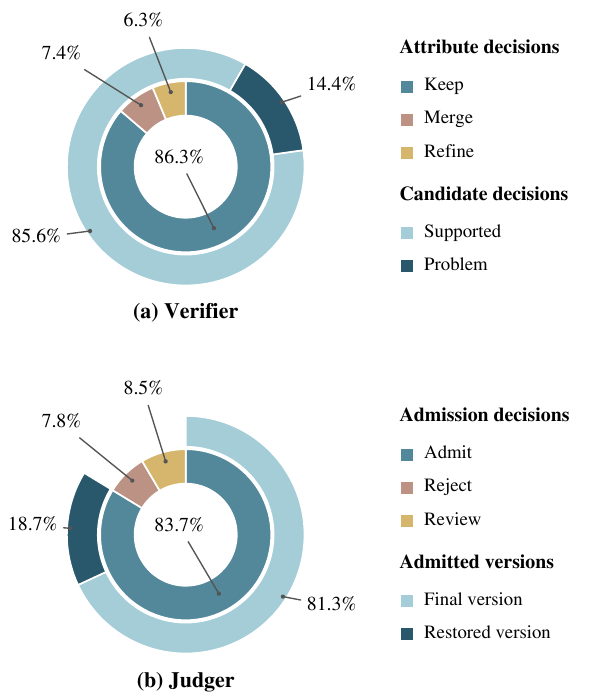}
\caption{Sub-agent performance analysis.
}   
\label{fig:rollout}
\end{figure}
\subsection{Performance Evaluation}
\myparagraph{Annotations and Metrics}
To limit annotation and inference costs, we randomly sample 0.1\% of products from each category (20,493 products for evaluation).
Human experts annotate all attribute--value pairs supported by each sampled product's title, reviews, and posts.
For each product, we perform one-to-one matching between extracted and reference sets at two levels.
At the attribute level, we match distinct attribute names by semantic equivalence.
At the value level, we count each distinct attribute--value pair separately.
A pair is a true positive only if both its attribute name and its value are semantically equivalent to those of a reference pair.
We provide the matching criteria in Appendix~\ref{app:match}.
For macro scores, we compute these metrics separately for each product category and report the average values across categories.
We provide the additional \textbf{cost analysis} and \textbf{case study} in Appendix~\ref{app:cost} and ~\ref{app:case}, respectively.

\myparagraph{Extraction Performance}
We compare TracePAVE with three baselines: 
(1) Direct Extraction. 
For each product, we prompt the LLM to identify the attributes described in its title, reviews, and posts and return the corresponding attribute–value pairs.
(2) Extraction + Verification.
We first extract candidate pairs using Direct Extraction. 
A verifier then checks each pair against the product text.
(3) AutoPKG~\citep{hongwimol2026autopkg}. It proposes attributes for each product type, extracts their values, and merges equivalent entries in the catalog. 
We use its text-only setting with our pre-defined product types.
We evaluate two variants of TracePAVE.
Agent Admission uses only automatically admitted attribute–value pairs to update the schema for the next batch, while Human Review also uses pairs that reviewers extract from candidates referred by the judger.
Table~\ref{tab:tracepave-results} shows that TracePAVE with agent admission outperforms all three baselines in both micro and macro F1.
Adding human review recovers valid attribute--value pairs from uncertain candidates. For attribute keys, micro and macro recall both increase by 1.3 percentage points. For attribute values, micro and macro recall increase by 3.1 and 3.2 percentage points, respectively.

\subsection{Ablation Study}
\myparagraph{Key Component Ablation}
We conduct an ablation study with two variants: (1) w/o Claim Discovery, which directly extracts attribute--value candidates from product texts without claim discovery;
and (2) w/o Reverse Verification, which generates the judger decisions based on the latest candidate versions, product categories and original product texts.
From the result in Table~\ref{tab:tracepave-results}, we make the following observations:
(1) Claim Discovery helps identify more product information.
Removing it lowers micro recall by 4.7\% for attribute keys and 4.2\% for values.
(2) Using only the latest version lowers micro recall for attribute keys by 5.3\% and micro precision for values by 3.4\%, demonstrating that reverse verification helps to recover correct versions when later revisions introduce errors. 

\begin{figure}
    \centering
    \includegraphics[width=1.0\linewidth]{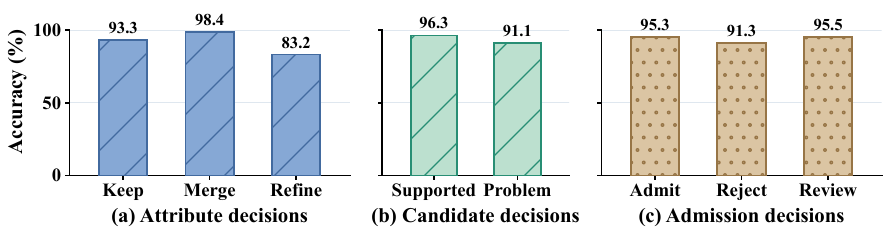}
    \caption{Decision accuracy.}
    \label{fig:acc}
\end{figure}

\myparagraph{Verifier Analysis}
To assess the effectiveness of the verifier, we sample 15,000 task trajectories and manually label each attribute screening and value verification decision in the first refinement round of each trajectory.
We report the distribution of the verifier’s decisions in Figure~\ref{fig:rollout}(a) and the accuracy of each decision type in Figure~\ref{fig:acc} (a) and (b).
The verifier maps 7.4\% and 6.3 \% of proposed attributes to merge and refine with 98.4\% and 83.2\% accuracy, demonstrating its ability to prevent schema redundancy and identify inappropriate attributes.
At the value level, the verifier marks 14.4\% of candidates as problematic. 
Human reviewers confirm 91.1\% of these decisions are correct, showing that the verifier can reliably identify extraction errors.

\myparagraph{Judger Analysis}
Following the same evaluation protocol, we report the distribution and accuracy of the judger’s decisions. Figure~\ref{fig:rollout} (b) shows that the judger admits 83.7\% of candidates, rejects 7.8\%, and refers 8.5\% for human review. 
Of the admitted pairs, 18.7\% come from earlier rounds, showing that reverse verification helps recover valid pairs lost during refinement. Figure~\ref{fig:acc} (c) shows that 95.3\% of admission decisions and 91.3\% of rejection decisions are correct.

\subsection{Downstream A/B Tests}
We conducted a two-week online A/B test to evaluate the effect of adding attribute values extracted by TracePAVE to the product search index.
The explicit retrieval path matches terms parsed from a query against these indexed values.
We measure the coverage of this path using two \emph{breadth ratios}: the fraction of exposures involving an item retrieved by the path and the corresponding fraction of clicks.
If multiple paths retrieve the same item, we count the event for each path.
As shown in Table~\ref{tab:downstream}, the exposure and click breadth ratios increased by 27.4 and 28.3 percentage points, respectively, indicating broader coverage by the explicit semantic retrieval path.
We also report \emph{Exclusively Attributed Orders}, defined as the percentage of purchased items retrieved only by the explicit path, and \emph{Orders per User}, defined as the average number of valid search orders per daily active user.
Table~\ref{tab:downstream} reports the improvement of each metric over the control group.
With the enriched index, Exclusively Attributed Orders increased by 2.84\%, and Orders per User increased by 0.60\%, indicating the effectiveness of the extracted product information.effectiveness of extracted product information.

\begin{table}[t]
\centering
\small
\setlength{\tabcolsep}{8pt}
\caption{Online A/B tests. Improvements are statistically significant with p < 0.05 on a paired
t-test.}
\begin{tabular}{lr}
\toprule
\textbf{Metric} & \textbf{Improvement} \\
\midrule
\rowcolor{ResultBlue}\multicolumn{2}{l}{\textit{Explicit Semantic Retrieval}} \\
Exposure Breadth Ratio & +27.4 pp\\
Click Breadth Ratio    & +28.3 pp\\
Exclusively Attributed Orders & +2.84\%\\
Order per User    & +0.60\% \\
\bottomrule
\end{tabular}
\label{tab:downstream}
\end{table}

\section{Conclusion}
We propose TracePAVE, a batch-wise multi-agent framework for product attribute–value extraction. 
The extractor identifies claims in product text and maps them to the category schema. 
The verifier screens proposed attributes for validity and redundancy, checks extracted values against the source text, and provides feedback for refinement. 
The judger reviews the revision history of candidate, admitting supported versions and referring unresolved cases for human review.
Human evaluation on a real-world e-commerce product dataset demonstrates high extraction quality of TracePAVE.
Online A/B tests further demonstrate the utility of the extracted product information.

\bibliography{custom}

@article{amsl2023presenting,
  title={Presenting products on websites--the importance of information quality criteria for online shoppers},
  author={Amsl, Sarah and Watson, Iain and Teller, Christoph and Wood, Steve},
  journal={International Journal of Retail \& Distribution Management},
  volume={51},
  number={9-10},
  pages={1213--1238},
  year={2023},
  publisher={Emerald Publishing Limited}
}

@inproceedings{satyadharma2025auto,
  title={Auto prompting without training labels: An LLM cascade for product quality assessment in e-commerce catalogs},
  author={Satyadharma, Soham and Sheikholeslami, Fatemeh and Kaul, Swati and Batur, Aziz Umit and Khan, Suleiman A},
  booktitle={Proceedings of the 2025 Conference on Empirical Methods in Natural Language Processing: Industry Track},
  pages={937--953},
  year={2025}
}

@inproceedings{yuan2025semi,
  title={A Semi-supervised Scalable Unified Framework for E-commerce Query Classification},
  author={Yuan, Chunyuan and Zhang, Chong and Fang, Zhen and Pang, Ming and Jiang, Xue and Peng, Changping and Lin, Zhangang and Law, Ching},
  booktitle={Proceedings of the 63rd Annual Meeting of the Association for Computational Linguistics (Volume 6: Industry Track)},
  pages={1263--1271},
  year={2025}
}

@inproceedings{xu2024mind,
  title={Mind: Multimodal shopping intention distillation from large vision-language models for e-commerce purchase understanding},
  author={Xu, Baixuan and Wang, Weiqi and Shi, Haochen and Ding, Wenxuan and Jing, Huihao and Fang, Tianqing and Bai, Jiaxin and Liu, Xin and Yu, Changlong and Li, Zheng and others},
  booktitle={Proceedings of the 2024 Conference on Empirical Methods in Natural Language Processing},
  pages={7800--7815},
  year={2024}
}

@inproceedings{huang2025attributeforge,
  title={AttributeForge: an agentic LLM framework for automated product schema modeling},
  author={Huang, Yunhan and Ramo, Klevis and Iovine, Andrea and Monteiro, Melvin and Gokalp, Sedat and Bakshi, Arjun and Turalic, Hasan and Kumar, Arsh and Neumeier, Jona and Yates, Ripley and others},
  booktitle={Proceedings of the 2025 Conference on Empirical Methods in Natural Language Processing: Industry Track},
  pages={2106--2121},
  year={2025}
}

@inproceedings{kolasani2026progressive,
  title={Progressive Fine-Tuning for Cost-Effective Structured Attribute Generation in E-commerce},
  author={Kolasani, Lakshman and Dezaki, Fatemeh Taheri},
  booktitle={Proceedings of the 64th Annual Meeting of the Association for Computational Linguistics (ACL 2026)},
  pages={585--591},
  year={2026}
}

@inproceedings{dong2020autoknow,
  title={Autoknow: Self-driving knowledge collection for products of thousands of types},
  author={Dong, Xin Luna and He, Xiang and Kan, Andrey and Li, Xian and Liang, Yan and Ma, Jun and Xu, Yifan Ethan and Zhang, Chenwei and Zhao, Tong and Blanco Saldana, Gabriel and others},
  booktitle={Proceedings of the 26th ACM SIGKDD International Conference on Knowledge Discovery \& Data Mining},
  pages={2724--2734},
  year={2020}
}

@article{de2018aspect,
  title={An aspect-driven method for enriching product catalogs with user opinions},
  author={de Melo, Tiago and da Silva, Altigran and de Moura, Edleno S},
  journal={Journal of the Brazilian Computer Society},
  volume={24},
  number={1},
  pages={15},
  year={2018},
  publisher={Springer}
}

@inproceedings{karamanolakis2020txtract,
  title={Txtract: Taxonomy-aware knowledge extraction for thousands of product categories},
  author={Karamanolakis, Giannis and Ma, Jun and Dong, Xin Luna},
  booktitle={Proceedings of the 58th Annual Meeting of the Association for Computational Linguistics},
  pages={8489--8502},
  year={2020}
}

@inproceedings{zhang2021alicg,
  title={Alicg: Fine-grained and evolvable conceptual graph construction for semantic search at alibaba},
  author={Zhang, Ningyu and Jia, Qianghuai and Deng, Shumin and Chen, Xiang and Ye, Hongbin and Chen, Hui and Tou, Huaixiao and Huang, Gang and Wang, Zhao and Hua, Nengwei and others},
  booktitle={Proceedings of the 27th ACM SIGKDD conference on knowledge discovery \& data mining},
  pages={3895--3905},
  year={2021}
}

@inproceedings{yu2024cosmo,
  title={COSMO: A large-scale e-commerce common sense knowledge generation and serving system at Amazon},
  author={Yu, Changlong and Liu, Xin and Maia, Jefferson and Li, Yang and Cao, Tianyu and Gao, Yifan and Song, Yangqiu and Goutam, Rahul and Zhang, Haiyang and Yin, Bing and others},
  booktitle={Companion of the 2024 International Conference on Management of Data},
  pages={148--160},
  year={2024}
}

@inproceedings{li2025open,
  title={Open-world attribute mining for e-commerce products with multimodal self-correction instruction tuning},
  author={Li, Jiaqi and Li, Yanming and Shen, Xiaoli and Zhang, Chuanyi and Qi, Guilin and Bi, Sheng},
  booktitle={Proceedings of the 63rd Annual Meeting of the Association for Computational Linguistics (Volume 1: Long Papers)},
  pages={1702--1714},
  year={2025}
}

@inproceedings{hongwimol2026autopkg,
  title={AutoPKG: An Automated Framework for Dynamic E-commerce Product-Attribute Knowledge Graph Construction},
  author={Hongwimol, Pollawat and Shang, Haoning and Wang, Chutong and Wan, Zhichao and Gao, Yi and Li, Yuanming and Gui, Lin and Sun, Wenhao and Yu, Cheng},
  booktitle={Findings of the Association for Computational Linguistics: ACL 2026},
  pages={15622--15650},
  year={2026}
}

@inproceedings{brinkmann2024extractgpt,
  title={Extractgpt: Exploring the potential of large language models for product attribute value extraction},
  author={Brinkmann, Alexander and Shraga, Roee and Bizer, Christian},
  booktitle={International Conference on Information Integration and Web Intelligence},
  pages={38--52},
  year={2024},
  organization={Springer}
}

@inproceedings{hongwimol2025gavel,
  title={Gavel: Generative attribute-value extraction using llms on llm-augmented datasets},
  author={Hongwimol, Pollawat and Sheng, Dong and Zhang, Li and Liu, Kai and Wang, Xiufei},
  booktitle={Proceedings of the 4th International Workshop on Knowledge-Augmented Methods for Natural Language Processing},
  pages={81--90},
  year={2025}
}

@inproceedings{putthividhya2011bootstrapped,
  title={Bootstrapped named entity recognition for product attribute extraction},
  author={Putthividhya, Duangmanee and Hu, Junling},
  booktitle={Proceedings of the 2011 conference on empirical methods in natural language processing},
  pages={1557--1567},
  year={2011}
}

@inproceedings{zheng2018opentag,
  title={Opentag: Open attribute value extraction from product profiles},
  author={Zheng, Guineng and Mukherjee, Subhabrata and Dong, Xin Luna and Li, Feifei},
  booktitle={Proceedings of the 24th ACM SIGKDD international conference on knowledge discovery \& data mining},
  pages={1049--1058},
  year={2018}
}

@inproceedings{zhang2022oa,
  title={Oa-mine: Open-world attribute mining for e-commerce products with weak supervision},
  author={Zhang, Xinyang and Zhang, Chenwei and Li, Xian and Dong, Xin Luna and Shang, Jingbo and Faloutsos, Christos and Han, Jiawei},
  booktitle={Proceedings of the ACM Web Conference 2022},
  pages={3153--3161},
  year={2022}
}

@inproceedings{xu2023towards,
  title={Towards open-world product attribute mining: A lightly-supervised approach},
  author={Xu, Liyan and Zhang, Chenwei and Li, Xian and Shang, Jingbo and Choi, Jinho D},
  booktitle={Proceedings of the 61st Annual Meeting of the Association for Computational Linguistics (Volume 1: Long Papers)},
  pages={12223--12239},
  year={2023}
}

@article{wei2022chain,
  title={Chain-of-thought prompting elicits reasoning in large language models},
  author={Wei, Jason and Wang, Xuezhi and Schuurmans, Dale and Bosma, Maarten and Xia, Fei and Chi, Ed and Le, Quoc V and Zhou, Denny and others},
  journal={Advances in neural information processing systems},
  volume={35},
  pages={24824--24837},
  year={2022}
}

\clearpage
\appendix
\raggedbottom

\tcbset{paperpanel/.style={
  enhanced,
  unbreakable,
  colback=white,
  colframe=black!40,
  colbacktitle=black!6,
  coltitle=black,
  boxrule=.4pt,
  arc=.6mm
}}

\newtcolorbox{paperprompt}[1]{
  paperpanel,
  title={#1},
  fonttitle=\bfseries,
  fontupper=\small,
  left=2mm,right=2mm,top=1.5mm,bottom=1.5mm,
  before upper={
    \raggedright
    \setlength{\parindent}{0pt}
    \setlength{\parskip}{3pt}
  }
}

\newtcolorbox{papercase}[1]{
  paperpanel,
  title={#1},
  fonttitle=\small\bfseries,
  left=1.8mm,right=1.8mm,top=1.4mm,bottom=1.4mm
}

\newenvironment{fullpanel}
  {\par\noindent\begin{minipage}{\linewidth}}
  {\end{minipage}\par}

\section{Batch-Wise Processing}
\label{app:batch}

\noindent\resizebox{\columnwidth}{!}{%
\begin{minipage}{1.07\columnwidth}
\csname @twocolumnfalse\endcsname
\begin{algorithm}[H]
\caption{Batch-Wise Processing of TracePAVE}
\label{alg:tracepave}
\DontPrintSemicolon
\SetInd{0.5em}{0.8em}
\SetKwInput{KwIn}{Input}
\SetKwInput{KwOut}{Output}
\SetKw{Break}{break}
\SetKw{Discard}{discard}

\KwIn{Category $c$, batches $\{B_c^{(b)}\}_{b=1}^{M_c}$,
initial schema $S_c^{(0)}$, revision budget $T_{\max}$}
\KwOut{Product attribute--value pairs $\{Y_p\}$,
updated schema $S_c^{(M_c)}$}

\For{$b\gets1$ \KwTo $M_c$}{
    $A_c^{(b)},H_c^{(b)},R_c^{(b)}\gets\emptyset$\;

    \tcp{Claim discovery and key induction}
    \ForEach{$p\in B_c^{(b)}$}{
        $F_p\gets\bigcup_{UT_p^j\in UT_p}
        \mathrm{Extract}(UT_p^j,c)$\;
        $C_p\gets
        \mathrm{InduceAndDecide}(F_p,S_c^{(b-1)})$\;

        \ForEach{$c_i\in C_p$}{
            $c_i^{(0)}\gets c_i$;\quad
            $\tau_i\gets\langle\,\rangle$\;

            \tcp{Cascaded verification and refinement}
            \For{$t\gets0$ \KwTo $T_{\max}$}{
                $a_i^{(t)}\gets
                \mathrm{Screen}
                ((f_i^{(t)},\hat d_i^{(t)}),R_i^{(t)})$\;
                $y_i^{(t)}\gets\bot$\;

                \uIf{$a_i^{(t)}=\textsc{Keep}$}{
                    $y_i^{(t)}\gets
                    \mathrm{Verify}(c_i^{(t)},e_i^{(t)})$\;
                    Append $(c_i^{(t)},a_i^{(t)},y_i^{(t)})$
                    to $\tau_i$\;

                    \uIf{$y_i^{(t)}=\textsc{Supported}$}{
                        \Break\;
                    }
                    \ElseIf{$y_i^{(t)}=\textsc{Problem}$}{
                        \If{$t<T_{\max}$}{
                            $f_i^{(t+1)}\gets
                            \mathrm{Discover}
                            (c_i^{(t)},e_i^{(t)})$\;
                            $c_i^{(t+1)}\gets
                            \mathrm{InduceAndDecide}
                            (f_i^{(t+1)},S_c^{(b-1)})$\;
                        }
                    }
                }
                \Else{
                    Append $(c_i^{(t)},a_i^{(t)},y_i^{(t)})$
                    to $\tau_i$\;

                    \If{$t<T_{\max}$}{
                        \uIf{$a_i^{(t)}=\textsc{Merge}$}{
                            $c_i^{(t+1)}\gets
                            \mathrm{InduceAndDecide}
                            (c_i^{(t)},R_i^{(t)})$\;
                        }
                        \ElseIf{$a_i^{(t)}=\textsc{Refine}$}{
                            $c_i^{(t+1)}\gets
                            \mathrm{InduceAndDecide}
                            (c_i^{(t)},f_i^{(t)})$\;
                        }
                    }
                }
            }

            \tcp{Trajectory-based admission}
            $j_i\gets\mathrm{Judge}(\tau_i)$\;
            \uIf{$j_i=\textsc{Admit}$}{
                Add the selected version to $A_c^{(b)}$\;
            }
            \uElseIf{$j_i=\textsc{Refer}$}{
                $R_c^{(b)}\gets R_c^{(b)}\cup\{\tau_i\}$\;
            }
            \Else{
                \Discard the candidate\;
            }
        }
    }

    \tcp{Human extraction from referred evidence}
    \ForEach{$\tau_i\in R_c^{(b)}$}{
        $H_c^{(b)}\gets H_c^{(b)}
        \cup\mathrm{HumanExtract}(\tau_i)$\;
    }

    \tcp{Catalog and schema updates}
    \ForEach{$p\in B_c^{(b)}$}{
        $Y_p\gets\mathrm{GetPairs}
        (p,A_c^{(b)}\cup H_c^{(b)})$\;
    }
    $S_c^{(b)}\gets\mathrm{UpdateSchema}
    (S_c^{(b-1)},A_c^{(b)}\cup H_c^{(b)})$\;
}
\end{algorithm}
\end{minipage}}\par

We summarize the batch-wise workflow of TracePAVE in Algorithm~\ref{alg:tracepave}.
For batch $B_c^{(b)}$, we introduce three auxiliary sets: $A_c^{(b)}$ stores automatically admitted candidates, $R_c^{(b)}$ stores trajectories referred for human review, and $H_c^{(b)}$ stores valid attribute--value pairs extracted by human reviewers.
The symbol $\bot$ indicates that value verification has not been performed.

\section{Matching Criteria}
\label{app:match}
We instruct annotators to match extracted attribute--value pairs  with the reference set according to the following criteria.
At the attribute level, we consider two attribute keys semantically
equivalent if they describe the same property of the same product or
product component at the same level of specificity.
At the value level, an extracted attribute--value pair is counted as a
match only if its attribute key matches a reference key under this
criterion and its value is semantically equivalent to the corresponding reference value under the attribute definition.
For example, ``zipper closure = two-way zipper'' and
``zipper type = 2-way'' are treated as the same attribute--value pair, whereas ``front closure = zipper'' is
not matched.
\section{Cost Analysis}
\label{app:cost}
We evaluate the costs of TracePAVE against baselines regarding the number of candidates that require human review, GPU run time, and human review time. 
We report these metrics based on the results on 1000 products.
As shown in Table~\ref{tab:cost-per-10k}, TracePAVE extracts more information about product features from unstructured product text and selectively refers candidates for human review. Although it has the longest GPU runtime, its selective referral substantially reduces manual effort, enhancing the efficiency of industrial product attribute-value extraction.

\begin{table}[t]
  \centering
  \small
  \setlength{\tabcolsep}{3pt}
  \resizebox{1.0\columnwidth}{!}{%
    \begin{tabular}{@{}lrrrr@{}}
      \toprule
      Method
        & \shortstack{Num. of\\candidates}
        & \shortstack{Reviewed\\candidates}
        & \shortstack{GPU\\runtime (h)}
        & \shortstack{Human\\review (h)} \\
      \midrule
      Direct Extraction         & 2756 & 2756 & 1.93 & 28.30 \\
      Extraction + Verification & 2519 & 2519 & 2.87 & 25.50 \\
      AutoPKG (text-only)       & 2353 & 2353 & 3.85 & 23.50 \\
      TracePAVE                 & 3069 &  269 & 4.38 &  3.70 \\
      \bottomrule
    \end{tabular}%
  }
  \caption{GPU runtime on 4 $\times$ NVIDIA H20 GPUs and human
    review time per 1,000 products.}
  \label{tab:cost-per-10k}
\end{table}

\onecolumn

\section{Prompt Template}
\label{App:prompt}

\begin{paperprompt}{E1. Extractor prompt: Claim discovery}
\textbf{Instruction:} You are a product attribute--value extraction agent.
You are provided with a product category and its definition, a product
name, and one source text. Extract claims about the product's
characteristics, functions, or use.

\textbf{Input:}\\
Product category and definition: \texttt{\{category\_definition\}}\\
Product name: \texttt{\{product\_name\}}\\
Source text: \texttt{\{source\_text\_unit\}}

\textbf{Extraction rules:}
For each claim, identify the product or part being described, state
its feature and any condition under which it applies, and quote the
words that support it. Omit comments about delivery, store service,
or personal preference unless they describe a concrete product feature.

\textbf{Revision context (insert only after \texttt{PROBLEM}):}\\
Previous claim: \texttt{\{previous\_claim\}}\\
Previous candidate: \texttt{\{key, definition, value, claim\_id\}}\\
Verifier feedback: \texttt{\{reason\}}\\
Recheck only the flagged claim against the source text. Correct the
feature, object, or supporting quote as needed. Keep the original
Claim ID. If the text does not support the claim, return an empty list.

\textbf{Output:} Return one record per supported claim, or an empty list
if there are none:
\texttt{\{Claim ID | Object | Feature | Evidence\}}.
\end{paperprompt}

\begin{paperprompt}{E2. Extractor prompt: Key induction}
\textbf{Instruction:} You are a product attribute--value extraction agent.
You are provided with a product name and category and one claim extracted
from the product text. The claim identifies the object, its feature,
and the supporting evidence. Propose an attribute key and its definition.

\textbf{Input:}\\
Product category: \texttt{\{product\_category\}}\\
Product name: \texttt{\{product\_name\}}\\
Claim: \texttt{\{Claim ID | Object | Feature | Evidence\}}

\textbf{Induction rules:}
Choose a key that is appropriate for the product category and captures
the characteristic described in the claim. Define what the key records
at the level of detail supported by the evidence.

\textbf{Revision context (insert only after \texttt{REFINE}):}\\
Previous proposal: \texttt{\{proposed\_key, definition\}}\\
Verifier feedback: \texttt{\{reason\}}\\
Revisit the claim and its supporting quote. Revise the key, its
definition, or both to address the issue identified by the verifier.

\textbf{Output:} Return one proposal for the given claim:
\texttt{\{Claim ID | Proposed key | Definition\}}.
\end{paperprompt}

\begin{fullpanel}
\begin{paperprompt}{E3. Extractor prompt: Key alignment and value extraction}
\textbf{Instruction:} You are a product attribute--value extraction agent.
You are provided with a claim, a proposed attribute key and its
definition, and related keys retrieved from the existing schema and
the current batch. Select the attribute key and extract its value.

\textbf{Input:}\\
Claim: \texttt{\{Claim ID | Object | Feature | Evidence\}}\\
Proposed attribute: \texttt{\{Key | Definition\}}\\
Retrieved attributes: \texttt{\{keys\_and\_definitions\}}

\textbf{Alignment rules:}
Reuse a retrieved key and its definition if it describes the same
characteristic as the proposed key at the same level of detail.
Otherwise, use the proposed key and definition. Extract the value
supported by the evidence for the selected key and the object named
in the claim.

\textbf{Revision context (insert only after \texttt{MERGE}):}\\
Previous candidate: \texttt{\{key, definition, value, claim\_id\}}\\
Suggested matching key: \texttt{\{retrieved\_key\}}\\
Verifier feedback: \texttt{\{reason\}}\\
Compare the suggested key with the previous key using their definitions
and the claim. Reuse the suggested key if it meets the alignment
criteria. Otherwise, check the remaining retrieved keys before deciding
whether to retain the proposed key.

\textbf{Output:} Return one candidate for the given claim:
\texttt{\{Attribute Key | Definition | Value | Claim ID\}}.
\end{paperprompt}
\captionof{figure}{Prompt template of the extractor.}
\label{fig:prompt-extractor}
\end{fullpanel}

\begin{paperprompt}{V1. Verifier prompt: Attribute screening}
\textbf{Instruction:} You are a product attribute--value verification
agent. You are provided with a product name and category, a claim
describing a feature of the product or one of its parts, and the
attribute key selected to describe that feature. You are also given
related keys retrieved from the schema and their definitions. Apply
the screening criteria in order. Record a brief finding for each
applicable criterion, then decide whether to keep, refine, or merge
the selected key.

\textbf{Input:}\\
Product category: \texttt{\{product\_category\}}\\
Product name: \texttt{\{product\_name\}}\\
Claim: \texttt{\{Claim ID | Object | Feature | Evidence\}}\\
Selected attribute: \texttt{\{ Key | Definition\}}\\
Retrieved attributes: \texttt{\{keys\_and\_definitions\}}

\textbf{Screening rules:}\\
(1) \textbf{Attribute soundness.} Is it reasonable for the product or
part named in the claim to have this attribute in the given category?
Record \texttt{PASS} or \texttt{FAIL} and give a brief reason.\\
(2) \textbf{Definition fidelity.} Compare the key and its definition
with the feature described in the cited evidence. Record \texttt{PASS}
if they describe that feature accurately. Otherwise, record
\texttt{FAIL} and identify the mismatch.\\
(3) \textbf{Schema redundancy.}
Return \texttt{SKIPPED} if either of the first two
checks fails.
If both checks pass, compare the
selected key and its definition with the retrieved keys and their
definitions. Return \texttt{MERGE} if the selected key duplicates
another key that describes the same characteristic at the same level
of detail. Name the matching key. Otherwise, return \texttt{KEEP}.

\textbf{Final decision:} Return \texttt{REFINE} if soundness or fidelity
fails, and state what needs to change. If both pass, return
\texttt{MERGE} for a duplicate key and \texttt{KEEP} for a reused or
distinct key.

\textbf{Output:}\\
\texttt{Claim ID: \{claim\_id\}}\\
\texttt{Attribute soundness: PASS/FAIL | \{brief reason\}}\\
\texttt{Definition fidelity: PASS/FAIL | \{supporting evidence or mismatch\}}\\
\texttt{Schema redundancy: MERGE/KEEP/SKIPPED | \{matching retrieved key if MERGE\}}\\
\texttt{Final decision: KEEP/MERGE/REFINE | \{what needs to change if REFINE\}}
\end{paperprompt}

\begin{fullpanel}
\begin{paperprompt}{V2. Verifier prompt: Value verification}
\textbf{Instruction:} You are a product attribute--value verification
agent. You are provided with a product name and category, the original
product text, and a claim describing a feature of the product or one
of its parts. You are also given the attribute key that passed
screening, its definition, and the extracted value. Check the evidence
for the value, then identify the object to which the text assigns it.
Record both findings before returning your decision.

\textbf{Input:}\\
Product category: \texttt{\{product\_category\}}\\
Product name: \texttt{\{product\_name\}}\\
Source text: \texttt{\{source\_text\_unit\}}\\
Claim: \texttt{\{Claim ID | Object | Feature | Evidence\}}\\
Candidate: \texttt{\{Attribute Key | Definition | Value | Claim ID\}}

\textbf{Verification rules:}\\
(1) \textbf{Evidence correctness.} Read the cited passage in context.
Does it support the extracted value under the given attribute
definition? Record \texttt{PASS} and quote the supporting words,
or record \texttt{FAIL} and identify what the passage does not
establish.\\
(2) \textbf{Object assignment.} Which product or part does the passage
describe? Record \texttt{PASS} if it assigns the value to the object
named in the claim. Record \texttt{FAIL} if it describes a different
object or does not establish the assignment.

\textbf{Final decision:} Return \texttt{SUPPORTED} if both checks pass.
Otherwise, return \texttt{PROBLEM} and state what the extractor needs
to revisit.

\textbf{Output:}\\
\texttt{Claim ID: \{claim\_id\}}\\
\texttt{Evidence correctness: PASS/FAIL | \{supporting quote or mismatch\}}\\
\texttt{Object assignment: PASS/FAIL | \{object identified in the text, if any\}}\\
\texttt{Decision: SUPPORTED/PROBLEM | \{requested correction, if any\}}
\end{paperprompt}
\captionof{figure}{Prompt Template of the verifier.}
\label{fig:prompt-verifier}
\end{fullpanel}

\begin{fullpanel}
\begin{paperprompt}{J1. Judger prompt: Reverse verification and candidate admission}
\textbf{Instruction:} You are a product attribute-value admission agent. You need to decide which product attribute--value pairs to add to a product catalog.
An extractor has read a product text and proposed an attribute--value pair.
A verifier has checked the proposed attribute and its value.
When the verifier flags a problem, the extractor may
revise the proposal and submit it again.
You are given the original text and an extractor-verifier interaction trajectory.
Use them to decide whether to accept one of the proposed attribute-value versions, send the case to a human reviewer, or reject it.

\textbf{Input:}\\
Product category: \texttt{\{product\_category\}}\\
Product name: \texttt{\{product\_name\}}\\
Source text: \texttt{\{source\_text\_unit\}}\\
Extractor--verifier interaction trajectory: \texttt{\{trajectory\}}

\textbf{Admission rules:}\\
(1) \textbf{Review the trajectory in reverse.} Start with the latest
candidate version. Use the source text and the verifier's feedback
from that round to check the attribute and value.\\
\emph{Attribute:} Is the key appropriate for the product category,
and does its definition capture the feature described in the claim?
If the feedback identifies a duplicate, check whether this version
still duplicates the existing key.\\
\emph{Value:} Does the cited text support the value under the key's
definition, and does it assign that value to the product or part
named in the claim?\\
(2) \textbf{Admit the most recent valid version.} If both checks pass,
return \texttt{ADMIT} with the attribute--value pair from that round.
Otherwise, continue to the preceding version and repeat the checks.\\
(3) \textbf{Decision.} If no version passes, examine the
cited text. Return \texttt{REFER} if it describes a concrete product
characteristic, function, or use, and state what remains unresolved.
Otherwise, return \texttt{REJECT}.

\textbf{Output:} Return one decision for the entire trajectory:\\
\texttt{\{ADMIT | Selected round | Object | Attribute Key | Value | Reason\}}\\
\texttt{\{REFER | Evidence | Unresolved issue\}}\\
\texttt{\{REJECT | Reason\}}
\end{paperprompt}
\captionof{figure}{Prompt template of the judger.}
\label{fig:prompt-judger}
\end{fullpanel}

\section{Case Study}
\label{app:case}

\begin{papercase}{Case 1. Refining the attribute key}
\footnotesize\raggedright

\casefield{Source: children's sneakers}
\emph{``I tied the laces once, and now my son just slips them on every
morning with the knot still in place.''}

\casefield{Round 0}
\par\noindent\textbf{E1}\quad
C1 \textbar{} sneakers \textbar{} can be put on with the laces still tied
\textbar{} ``my son just slips them on every morning with the knot still in place''

\par\noindent\textbf{E2}\quad
C1 \textbar{} Shoe design \textbar{} The construction style of the shoe.

\par\noindent\textbf{E3}\quad
Shoe design \textbar{} The construction style of the shoe. \textbar{} slip-on \textbar{} C1

\par\noindent\textbf{V1}\quad Claim ID: C1\\
Attribute soundness: PASS \textbar{} Sneakers can have a slip-on design.\\
Definition fidelity: FAIL \textbar{} The review describes how the child
puts the shoes on. It does not establish that they were designed as
slip-ons.\\
Schema redundancy: SKIPPED\\
Final decision: REFINE \textbar{} Use a key that records whether the
shoes can be slipped on with the laces tied.

\casefield{Round 1}
\par\noindent\textbf{E2}\quad
C1 \textbar{} Slip-on entry \textbar{} Whether the wearer can slip
the shoes on with the closure already fastened.

\par\noindent\textbf{E3}\quad
Slip-on entry \textbar{} Whether the wearer can slip the shoes on
with the closure already fastened. \textbar{} yes \textbar{} C1

\par\noindent\textbf{V1}\quad Claim ID: C1\\
Attribute soundness: PASS \textbar{} Slip-on entry applies to
lace-up sneakers.\\
Definition fidelity: PASS \textbar{} The child puts the shoes on
``with the knot still in place.''\\
Schema redundancy: KEEP\\
Final decision: KEEP

\par\noindent\textbf{V2}\quad Claim ID: C1\\
Evidence correctness: PASS \textbar{} ``my son just slips them on
every morning with the knot still in place''\\
Object assignment: PASS \textbar{} The child's sneakers.\\
Decision: SUPPORTED

\casefield{Judger}
\par\noindent\textbf{J1}\quad
ADMIT \textbar{} 1 \textbar{} sneakers \textbar{} Slip-on entry \textbar{} yes
\end{papercase}

\begin{papercase}{Case 2. Refining an attribute key for the hood lining}
\footnotesize\raggedright

\casefield{Source: children's parka}
\emph{``My daughter loves the fleece lining on this parka, especially
around her ears. The fleece comes off with the hood.''}

\casefield{Round 0}
\par\noindent\textbf{E1}\quad
C2 \textbar{} hood \textbar{} lined with fleece
\textbar{} ``the fleece lining on this parka''; ``The fleece comes
off with the hood.''

\par\noindent\textbf{E2}\quad
C2 \textbar{} Hood material
\textbar{} The main fabric used to make the hood.

\par\noindent\textbf{E3}\quad
Hood material \textbar{} The main fabric used to make the hood.
\textbar{} fleece \textbar{} C2

\par\noindent\textbf{V1}\quad Claim ID: C2\\
Attribute soundness: PASS \textbar{} A hood can be described by
its main fabric.\\
Definition fidelity: FAIL \textbar{} The reviewer identifies fleece
as the lining. The main fabric of the hood is unspecified.\\
Schema redundancy: SKIPPED\\
Final decision: REFINE \textbar{} Define the key specifically for
the material used to line the hood.

\casefield{Round 1}
\par\noindent\textbf{E2}\quad
C2 \textbar{} Hood lining material
\textbar{} The material used to line the inside of the hood.

\par\noindent\textbf{E3}\quad
Hood lining material \textbar{} The material used to line the
inside of the hood. \textbar{} fleece \textbar{} C2

\par\noindent\textbf{V1}\quad Claim ID: C2\\
Attribute soundness: PASS \textbar{} A parka hood can have a lining.\\
Definition fidelity: PASS \textbar{} The key captures the layer
identified by the words ``fleece lining.''\\
Schema redundancy: KEEP\\
Final decision: KEEP

\par\noindent\textbf{V2}\quad Claim ID: C2\\
Evidence correctness: PASS \textbar{} ``fleece lining''\\
Object assignment: PASS \textbar{} ``The fleece comes off with the hood.''\\
Decision: SUPPORTED

\casefield{Judger}
\par\noindent\textbf{J1}\quad
ADMIT \textbar{} 1 \textbar{} hood
\textbar{} Hood lining material \textbar{} fleece
\end{papercase}

\begin{papercase}{Case 3. Recovering an earlier candidate version}
\footnotesize\raggedright

\casefield{Source: women's coat}
\emph{``The coat fits me well. Both side pockets were stitched shut,
so I thought they were just for show. Once I snipped the stitches,
I could slip my hands inside. The sleeves are a little long on me.''}

\casefield{Round 0}
\par\noindent\textbf{E1}\quad
C3 \textbar{} side pockets \textbar{} can hold the wearer's hands
once the stitches are removed
\textbar{} ``Once I snipped the stitches, I could slip my hands inside.''

\par\noindent\textbf{E2}\quad
C3 \textbar{} Functional side pockets
\textbar{} Whether the coat has side pockets that can hold items.

\par\noindent\textbf{E3}\quad
Functional side pockets \textbar{} Whether the coat has side pockets
that can hold items. \textbar{} yes \textbar{} C3

\par\noindent\textbf{V1}\quad Claim ID: C3\\
Attribute soundness: PASS \textbar{} A coat can have functional side pockets.\\
Definition fidelity: PASS \textbar{} The wearer could put her hands
inside the pockets.\\
Schema redundancy: KEEP\\
Final decision: KEEP

\par\noindent\textbf{V2}\quad Claim ID: C3\\
Evidence correctness: FAIL \textbar{} ``Once I snipped the stitches''
describes the pockets after the reviewer altered them.\\
Object assignment: PASS \textbar{} The coat's side pockets.\\
Decision: PROBLEM \textbar{} The reviewer made the pockets functional
by cutting the stitches. Recheck whether they were functional when
the coat arrived.

\casefield{Round 1}
\par\noindent\textbf{E1}\quad
C3 \textbar{} side pockets \textbar{} decorative until the reviewer
cut the stitches
\textbar{} ``Once I snipped the stitches, I could slip my hands inside.''

\par\noindent\textbf{E2}\quad
C3 \textbar{} Functional side pockets
\textbar{} Whether the coat has side pockets that can hold items.

\par\noindent\textbf{E3}\quad
Functional side pockets \textbar{} Whether the coat has side pockets
that can hold items. \textbar{} no \textbar{} C3

\par\noindent\textbf{V1}\quad Claim ID: C3\\
Attribute soundness: PASS \textbar{} A coat can have decorative side pockets.\\
Definition fidelity: PASS \textbar{} The revised claim describes the
pockets as decorative when the coat arrived.\\
Schema redundancy: KEEP\\
Final decision: KEEP

\par\noindent\textbf{V2}\quad Claim ID: C3\\
Evidence correctness: PASS \textbar{} ``Once I snipped the stitches,
I could slip my hands inside.'' The reviewer had to alter the pockets
to make them usable.\\
Object assignment: PASS \textbar{} The coat's side pockets.\\
Decision: SUPPORTED

\casefield{Judger}
\par\noindent\textbf{J1}\quad
ADMIT \textbar{} 0 \textbar{} side pockets
\textbar{} Functional side pockets \textbar{} yes \textbar{} The attribute asks whether the pockets can hold items. The reviewer put her hands inside, supporting round 0.
\end{papercase}

\twocolumn
\begin{figure}[t]
\centering
\includegraphics[width=1.0\linewidth]{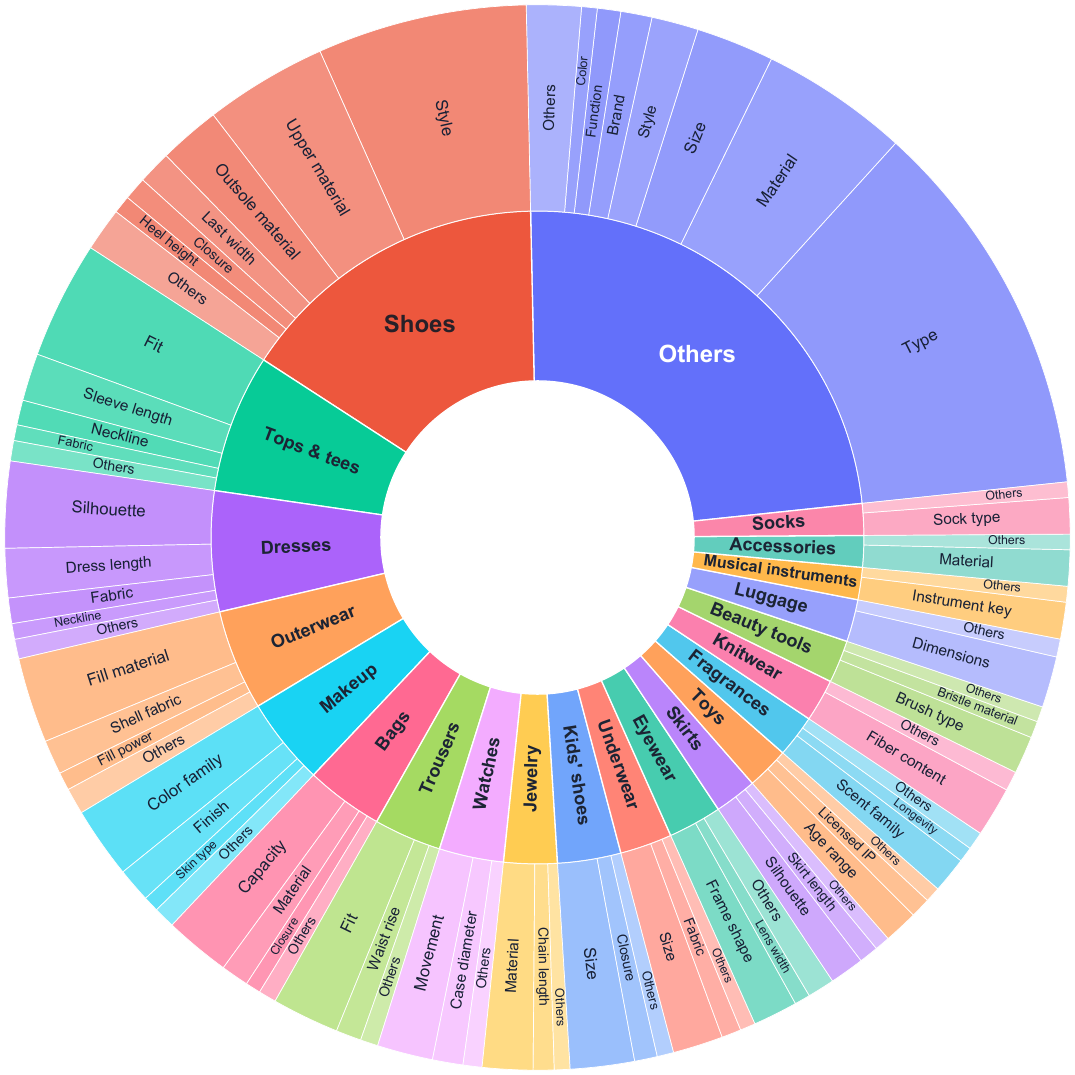}
\caption{An excerpt from the product taxonomy.
}   
\label{fig:excerpt}
\end{figure}

\section{Dataset Details}
\label{App:data}
We provide an excerpt from the dataset's product taxonomy in Figure~\ref{fig:excerpt}. The inner ring shows selected product categories, and the outer ring shows selected attribute keys for each category. At each level, \emph{Others} groups the remaining entries.

\section{Downstream A/B Test}
\label{app:downstream}

\myparagraph{Retrieval Model}
We evaluate TracePAVE on the product search system of a large-scale e-commerce platform, where users input free-form queries and the system retrieves relevant items from a catalog of 16 million products across 25 categories. 
The recall stage combines a multimodal vector retrieval model with a rule-based text retrieval path.
Concretely, the vector path is a four-tower network: a query encoder, an item text encoder and an item image encoder initialized from a Chinese-CLIP pretrained backbone, and a multimodal encoder that fuses the two item-side representations via cross-attention. 
We perform the retrieval by Approximate Nearest-Neighbor (ANN) search of the query vector over the item multimodal vectors. 
Although effective for head queries, similarity-based retrieval tends to miss long-tail items whose relevant attributes are absent from  its title and other surface text.
We therefore deploy an \emph{explicit semantic retrieval} path: the query is parsed by tokenization and named entity recognition into attribute terms, each term is matched against item attribute values in both raw and normalized forms, and the recognized attribute--value pairs are looked up in an inverted index over items.
We inject the extracted attribute--value pairs as structured records and materialize only the \emph{attribute values} as retrieval terms in each item's inverted tag field, keeping the index free of noisy attribute names.

\end{document}